# Hybrid plasma supported by microwave and laser radiation in $Ar:H_2:CH_4$ mixture

**S.V. Avtaeva[1,2,*], A.E. Medvedev[1], V.A. Pinaev[3]**

[1]Institute of Laser Physics SB RAS, 630090, Novosibirsk, Lavrentieva Ave., 15B,
[2]Novosibirsk State Technical University, 630073, Novosibirsk, K. Marx Ave. 20
[3]Institute of Thermophysics SB RAS, 630090, Novosibirsk, Lavrentieva Ave., 1

*Author to whom any correspondence should be addressed.

**E-mail:** avtaeva_sv@laser.nsc.ru

## Abstract

The effect of laser power and energy of laser pulses on characteristics of atmospheric-pressure hybrid plasma in an $Ar:H_2:CH_4$ mixture supported by pulsed-periodic microwave radiation (2.47 GHz) and a $CO_2$ laser (10.6 μm) in the chamber of an experimental plasma-chemical reactor designed to study the synthesis of diamond-like coatings is studied. Using optical emission spectroscopy methods, it is shown that at a constant microwave power an increase in the laser pulse energy leads to an increase in the electron density, as well as to an increase in the rotational and vibrational temperatures of $C_2$ molecules. The electron density in the hybrid plasma reaches $\sim 2 \cdot 10^{17}$ $cm^{-3}$ during the laser pulse, while in the time intervals between laser pulses the electron density drops to $\sim (3\text{-}6) \cdot 10^{15}$ $cm^{-3}$, but still significantly exceeds the electron density in the microwave plasma ($\sim 10^{15}$ $cm^{-3}$).

## 1. Introduction

Microwave (mw) discharge is widely used in plasma-chemical reactors for the synthesis of various materials, particularly nitrides and diamond-like coatings [1, 2]. At gas pressures significantly below atmospheric pressure, nonequilibrium mw plasma is characterized by high homogeneity and stability, enabling the production of high-quality diamond-like films [2-4]. However, the relatively low densities of charged particles in mw plasmas at low and medium pressures and, consequently, the low production rate of chemically active species restricts the growth rate of diamond-like films, which typically does not exceed several tens of microns per hour [5-8].

An increase in the density of charged and chemically active species can be achieved by introducing additional power into the mw plasma. In [9] it has been proposed to use radiation of a high-power pulsed $CO_2$ laser as a source of the additional power. Radiation from pulsed $CO_2$ lasers makes it possible to obtain plasma with a density of $\sim 10^{17}$ $cm^{-3}$ [10-12]. Laser-supported plasma can exist without an external electric field, far from the electrodes, in the form of a point source with unique characteristics such as high plasma temperature, high ionization degree, and high brightness, which opens up possibilities for a wide range of applications [13-20]. It is well known that laser radiation is successfully used to produce ablative plasma, including its subsequent use for the deposition of coatings and nanostructures for various purposes [21-24]. In [25, 26], $CO_2$ laser-supported plasma was used to deposit diamond-like films from the carbon-containing gas mixtures.

Laser radiation is absorbed by electrons in the plasma through a process called inverse bremsstrahlung, where electrons absorb electromagnetic field energy during collisions or when passing near ions [11]. When a photon is absorbed, the electron sharply increases its energy, and the heavy particle absorbs the excess momentum. The absorption coefficient of laser radiation increases with increasing electron density and decreases with increasing temperature. Electrons, having gained energy in the electromagnetic field of laser radiation, ionize the gas during collisions, releasing electrons, and the process becomes an avalanche. Thus, the absorption of laser radiation by the gas is accompanied by avalanche ionization and an increase in plasma density. Electron energy loss occurs due to elastic and inelastic collisions with neutral particles through the excitation of rotational and vibrational degrees of freedom of molecules and the excitation of electronic states.

The presence of the mw plasma in the laser beam waist zone should lead to an increase in the absorption of laser radiation at the early stage of optical breakdown and the rapid development of additional electron avalanches initiated by laser radiation.

According to the known concepts, after optical breakdown the strongly absorbing plasma will propagate in the direction opposite to the laser beam: i) a small plasma zone (in the focal region of the laser radiation) is heated up by the laser beam, reaches a critical density and strongly absorbs the laser radiation; ii) the electron density in the adjacent zones increases; iii) the adjacent pre-ionized zone, irradiated by the laser beam, is heated up and becomes absorbent. This is the stepwise mechanism of the so-called laser-induced absorption wave, formulated by Raiser using a hydrodynamic model and widely recognized [11, 27, 28]. The dominant mechanism of absorption wave propagation depends on the experimental conditions. Breakdown waves are formed in the case of a very small opening angle of the focused laser beam, whereas radiation waves arise at a very high laser power density. At a moderate laser power density and a sufficiently large opening angle, optical breakdown propagates as a detonation wave [11].

The presence of the mw field (2.47 GHz) in the region where the detonation wave originates can slow the propagation of the detonation wave by trapping electrons in the mw field, which reverses its direction every 0.2 ns, thereby maintaining a dense plasma in the mw field region. Therefore, maintaining the discharge by simultaneously injecting $CO_2$ laser and mw radiation into the gas can be promising for producing a dense plasma with dimensions significantly exceeding those of dense laser plasma and with a density significantly exceeding that of a mw discharge plasma.

In this paper characteristics of an atmospheric-pressure hybrid plasma in $89Ar:10H_2:1CH_4$ gas mixture, supported by mw and $CO_2$ laser radiation in the chamber of an experimental reactor [29], are studied depending on the laser power and the energy of laser pulses using the optical emission spectroscopy (OES).

## 2. Experimental setup

The schematic of the experimental plasma-chemical reactor used to generate atmospheric-pressure plasma (1.1 atm) supported by mw (2.47 GHz) and $CO_2$ laser (10.6 μm) radiation is shown in figure 1. Plasma was generated in a reactor chamber *1*, which was a quasi-cylindrical mw resonator modeled around the $TM_{011}$ mode. The mw resonator consists of a small and a large cone connected by a screw-thread.

A gas mixture is fed into the reactor chamber, creating an overpressure slightly above atmospheric pressure. The composition of the gas mixture is set by a multi-channel gas mixer, which controls the gas flow rate in each channel. The mw signal is generated by a magnetron *2*, which is fed by the pulse generator *3*, and is directed through a circulator *4* and a directional coupler *5* to a mw emitter *6*. When mw radiation is fed into the reactor chamber, gas breakdown occurs in the region of the main maximum of the standing electromagnetic wave near the chamber's top cover, forming a mw plasma *7* with a characteristic gas glow visible in the reactor window. The power supplied to the chamber is measured by a bolometer *8* with a measuring unit *9*. The electromagnetic field of the mw radiation in the chamber is obtained by a coupling loop *10*. The reflected microwave power is output through the C output of the circulator, part of it is separated by the directional coupler *5*, detected and fed to the oscilloscope *11* for measurement. The pulse radiation of a high-power convective $CO_2$ laser with a transverse discharge is directed with the copper mirror *12* into the reactor chamber through an evanescent waveguide *13*, where it is focused by a lens *14* (ZnSe, d = 50 mm, F = 250 mm) into a mw plasma bunch of ~20 mm in size, in which a hybrid plasma *15* is formed. The diameter of the laser beam focal spot was ~100 μm. When the $CO_2$ laser radiation is injected into the mw plasma, a bright flash of radiation is visually observed. A jet of plasma products exits the reactor through a cylindrical nozzle *16* with an internal diameter of 1 mm and is directed toward the substrate *17*.

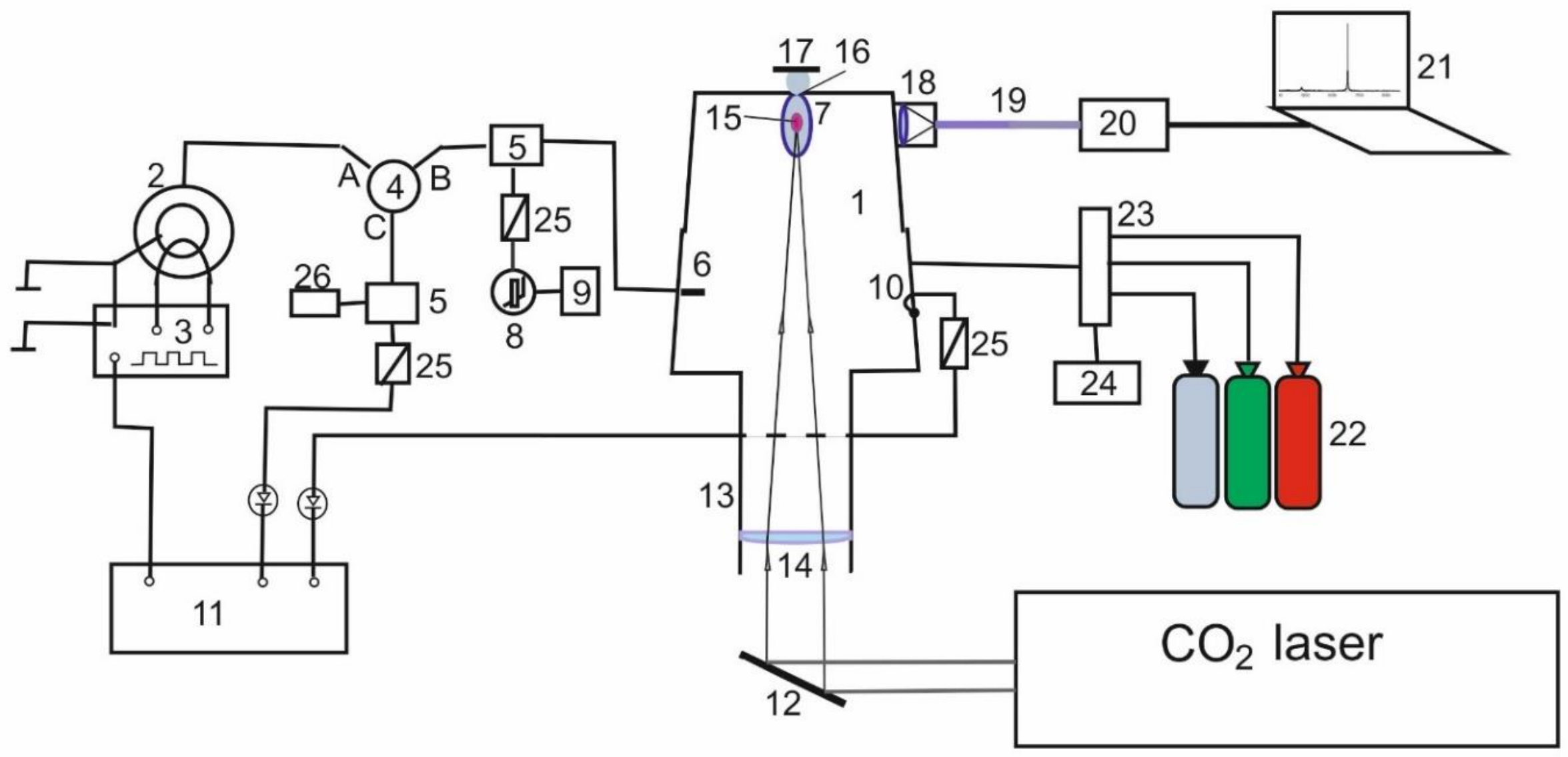

**Figure 1.** Schematic diagram of the experimental setup. 1 - chamber (quasi-cylindrical mw resonator), 2 - magnetron, 3 - pulse generator, 4 - circulator, 5 - directional couplers, 6 - mw radiation emitter, 7 - mw plasma bunch, 8 - thermoelectric converter (bolometer), 9 - measuring unit, 10 - feedback loop, 11 - oscilloscope, 12 - copper mirror, 13 - evanescent waveguide, 14 - long-focus lens, 15 - hybrid plasma region, 16 - cylindrical nozzle, 17 - substrate, 18 - collimator, 19 - optical fiber, 20 - HDSA spectrum analyzer, 21 - laptop, 22 - gas cylinders, 23 - gas mixer, 24 - gas mixer control unit, 25 - attenuators, 26 – mw radiation absorber.

Plasma radiation is collected by a collimator *18* with an input aperture of 15 mm diameter and directed into a light guide *19* which is connected with an entrance slit of the spectrum analyzer *20* (HDSA, Ångstrom & High Finesse, a resolution of 0.2-0.3 Ǻ in the wavelength region of 350-1000 nm). The spectrum is displayed on the laptop screen *21* and saved to a file. The spectra recording time was ranged from 2 to 30 s. In some experiments, the Avantes AvaSpec 2048-usb2-DT spectrometer with a spectral resolution of ~0.18 nm in the wavelength range of 350-600 nm was used instead of the HDSA spectrum analyzer.

**Table 1.** $CO_2$ laser pulse parameters ($\lambda=10.6$ μm, $\tau\approx0.5$ μs).

| Pulse repetition rate, kHz | Laser power, W | Pulse energy, mJ |
| --- | --- | --- |
| 3 | 140 | 46.7 |
| 15 | 370 | 24.7 |
| 30 | 520 | 17.3 |
| 60 | 670 | 11.2 |

The repetition rate $\nu_{LP}$ of laser pulses with a duration of ~0.5 μs was varied in the range of 3-60 kHz. The laser power $\bar{P}_{LR}$ and the pulse energy $E_{LP}$ related by the relation $\bar{P}_{LR} = E_{LP} \cdot \nu_{LP}$, are listed in Table 1. The microwave power supplied to the discharge in the form of rectangular pulses with a duration of 8 μs at a repetition rate of 25 kHz was 880 W.

## Results and discussions

In the mw discharge spectra narrow lines of atomic hydrogen of the Balmer series ($H_\alpha$, $H_\beta$), the Swan bands of molecular carbon ($C_2$), and lines of argon atoms (ArI) are observed. In the hybrid plasma spectra, an increase in the intensity and strong broadening of the atomic hydrogen and atomic argon lines were observed, while the intensity of the Swan bands changed only slightly. In addition, a large number of $Ar^+$ ion lines were observed in the hybrid plasma spectra in the wavelength range of 380-520 nm. A typical emission spectrum of the hybrid plasma in $89Ar:10H_2:1CH_4$ mixture is shown in figure 2.

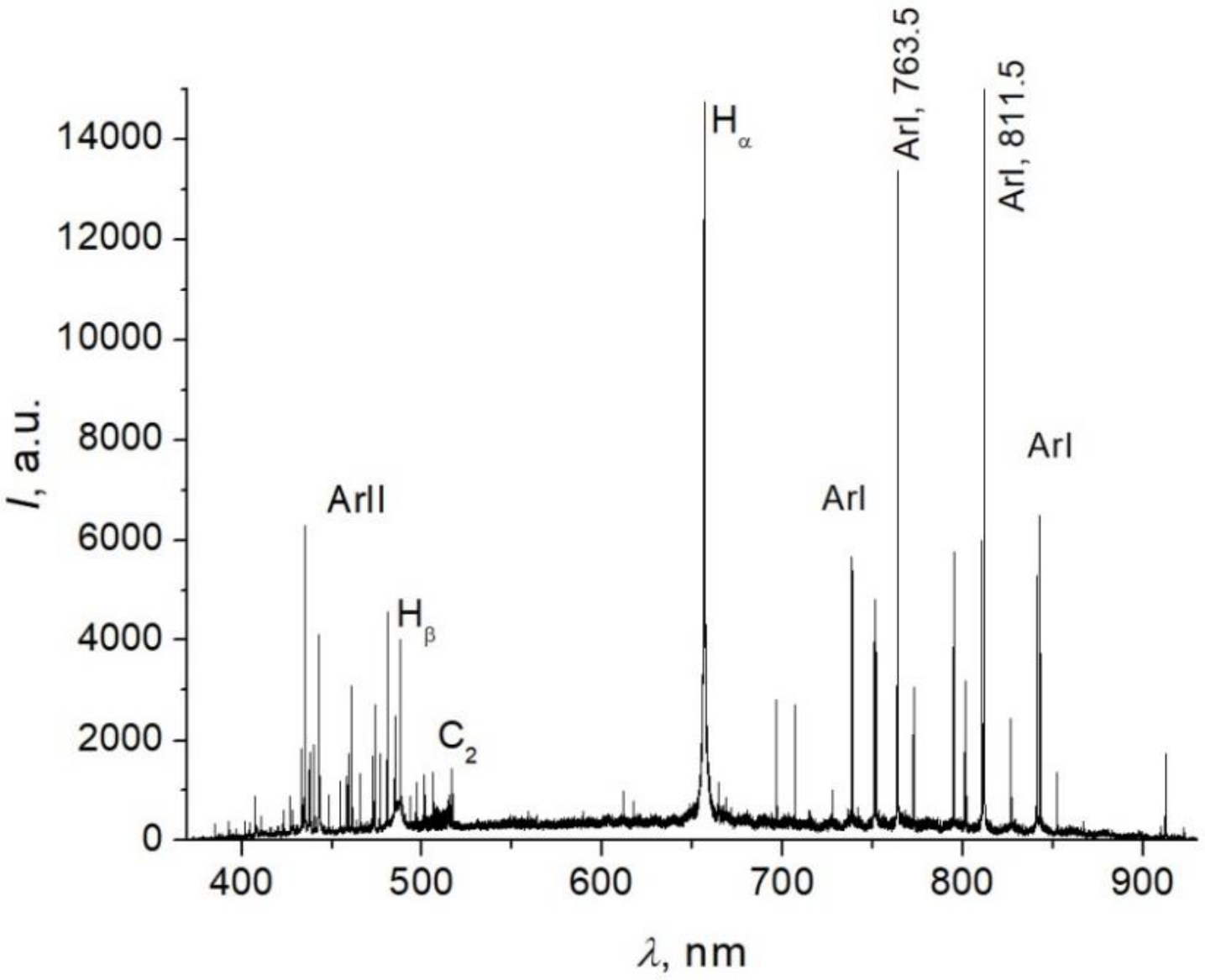

**Figure 2.** Typical emission spectrum of the hybrid plasma in a gas mixture of $89Ar:10H_2:1CH_4$ at a laser pulse repetition rate of 30 kHz.

The dependences of intensities of spectral lines of argon atoms and ions, hydrogen atoms and heads of (0-0) and (0-1) bands of the Swan system of the $C_2$ molecules in the hybrid plasma radiation on the $CO_2$ laser power are shown in Figure 3.

As figure 3 shows, with increasing laser power, the intensities of spectral lines of hydrogen atoms, argon atoms and ions, and the $C_2$ bands initially increase, reach a maximum, and then decrease with further increase in the power. The maximum intensity observed at the laser power of ~500 W is due to a decrease in the laser pulse energy with increasing the laser power and the pulse repetition rate. Initially, the intensity of spectral lines and bands increases with increasing laser power. However, an increase in the laser power with an increase in the repetition rate of laser pulses is accompanied by a decrease in their energy, which leads to a decrease in the electromagnetic field of laser radiation, the electron energy and density, rates of ionization and excitation and, as a consequence, a drop in the intensities of spectral lines and bands.

It was expected that increasing the laser pulse repetition rate and, accordingly, the laser power would lead to an increase in the degree of ionization of the gas mixture and an increase in its temperature. To estimate the gas temperature in the hybrid plasma, the rotational temperature of $C_2$ molecules was determined, which was assumed to be close to the gas temperature due to rapid rotational-translational relaxation [30]. The rotational temperature of the $C_2$ molecules was measured using the intensity distribution of rotational lines in the (0-0) vibronic band of the Swan system ($d^3\Pi_g \rightarrow a^3\Pi_u$ - transition).

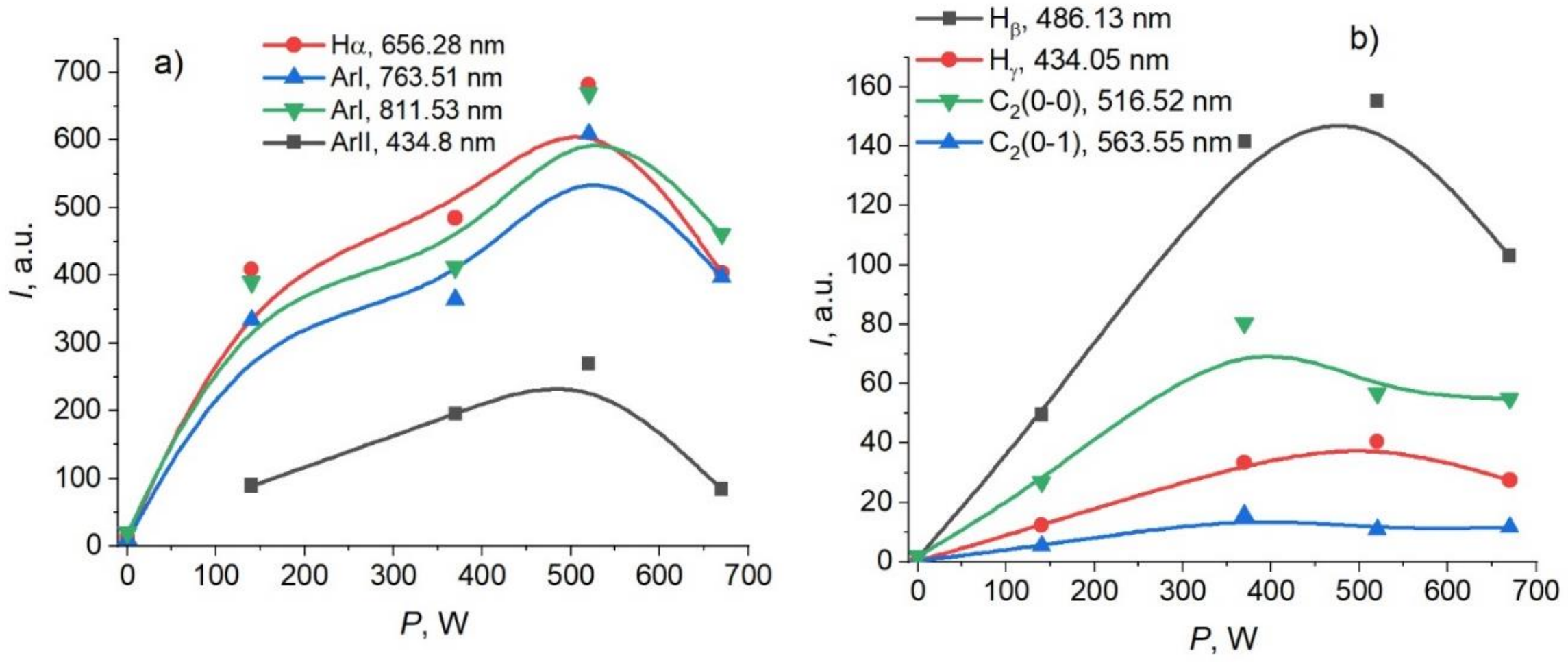

**Figure 3.** The intensities of some spectral lines and molecular bands in the radiation of the hybrid plasma as functions of the $CO_2$ laser power.

Within one vibronic band, the intensity of a rotational line with a quantum number N can be written as [31, 32]

$$I(v', v'', N', N'') = const \cdot \sigma^4_{N'N''} S_{N'N''} exp\left[-\frac{hcF(N')}{kT_r}\right], \tag{1}$$

where $v'$, $v''$ are vibrational quantum numbers, $F(N')$ is the value of the rotational term, $N'$, $N''$ are rotational quantum numbers, $S_{N'N''}$ is the line strength, $\sigma_{N'N''}$ is the wave number of the rotational line, and $h$, $c$, $k$ are known constants.

In the case of equilibrium (Boltzmann) distribution of molecules over rotational levels, the rotational temperature can be determined from the slope of the linear dependence of $Ln\left(\frac{I_{N'N''}}{S_{N'N''}}\right)$ on the energy of rotational levels ~ $F(N')$ using the formula

$$T_r = -\frac{hc}{k}\frac{\Delta F(N')}{\Delta \ln\left(\frac{I_{N'N''}}{S_{N'N''}}\right)}. \tag{2}$$

Eleven rotational lines of the P-branch of the (0-0) vibronic band of the Swan system were selected for plotting the dependence of $\ln\left(\frac{I_{N'N''}}{S_{N'N''}}\right)$ on $F(N')$. The spectral composition of the thermometric lines and values of the spectral constants for these lines were taken from [33]. The appearance of the (0-0) band of the Swan system in spectrum of the hybrid plasma, as well as the dependence of $\ln\left(\frac{I_{N'N''}}{S_{N'N''}}\right)$ on $F(N')$ for thermometric lines (Boltzmann plot) and its linear approximation by the least squares method are shown in figure 4.

The dependence of the rotational temperature of the $C_2$ molecules in the hybrid plasma on the laser power is shown in figure 5a. As figure 5a shows, although the gas temperature in the hybrid plasma is several hundred degrees higher than in the mw plasma ($P_{LR}$=0), increasing the laser power does not lead to an increase in the gas temperature; on the contrary, the gas temperature decreases. Figure 5b, which shows the same gas temperature as a function of the laser pulse energy, clearly displays a trend toward growth of the gas temperature with increasing the laser pulse energy, despite a decrease in the pulse repetition rate.

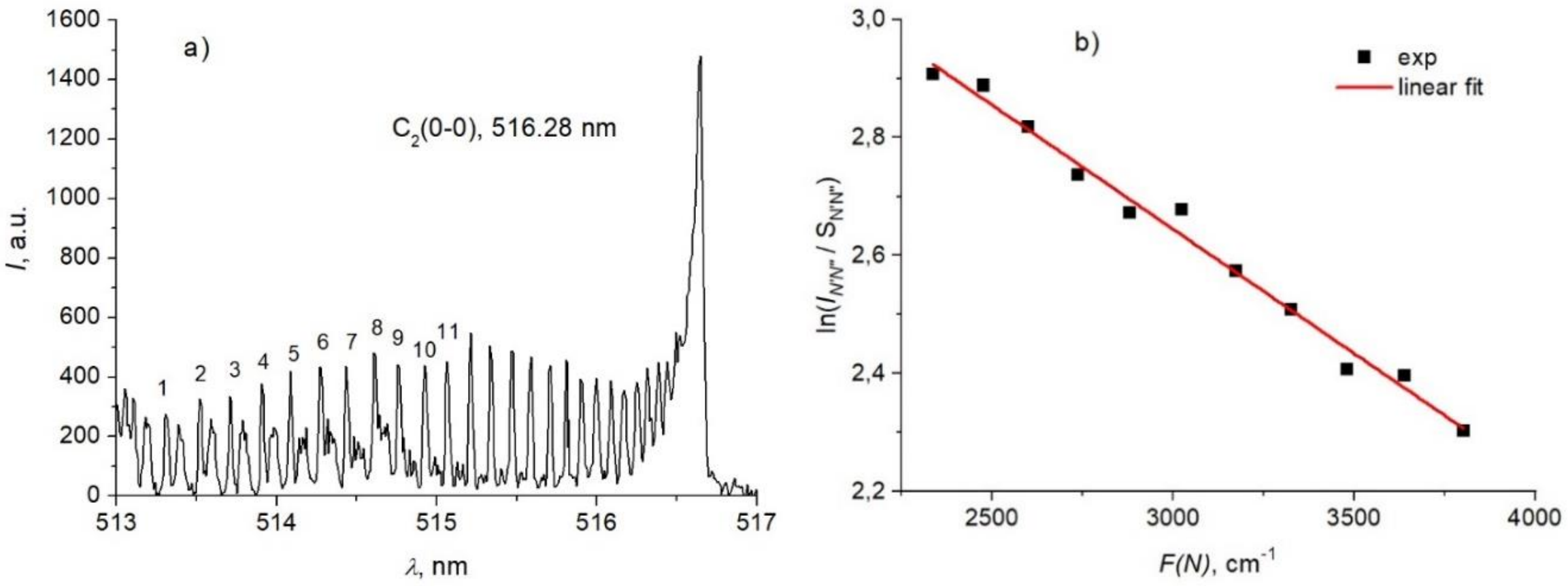

**Figure 4.** a) Typical image of the (0-0) band of the Swan system in the emission spectrum of the hybrid plasma in a mixture of $89Ar{:}10H_2{:}1CH_4$ at a laser pulse repetition rate of 60 kHz; b) Boltzmann plot and its linear approximation.

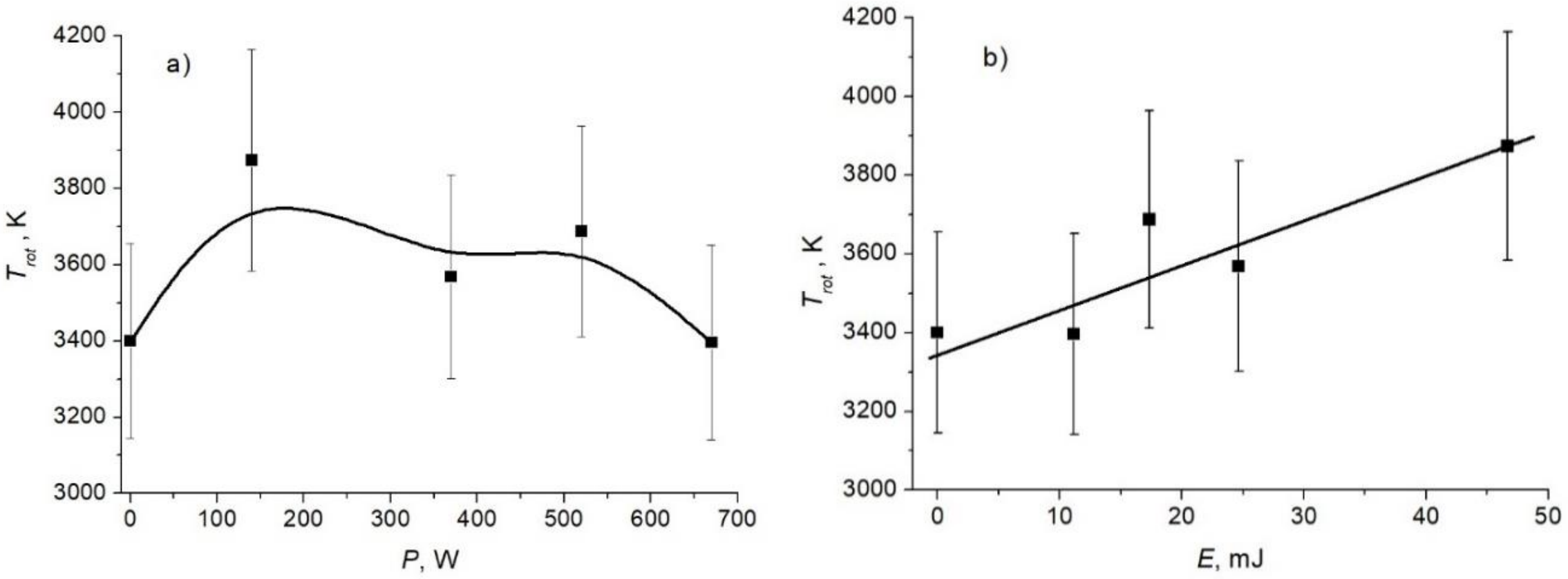

**Figure 5.** The dependence of the rotational temperature of $C_2(d^3\Pi_g)$ molecules in the hybrid plasma in in a mixture of $89Ar{:}10H_2{:}1CH_4$ on the laser power (a) and pulse energy (b).

Note that with an increase in the laser pulse repetition rate from 3 kHz to 60 kHz, the pulse energy decreases by a factor of 4.1, while the laser power increases by a factor of 4.8. The obtained dependence (figure 5) indicates that in the range of laser pulse repetition rates of 3-60 kHz, the energy introduced into the plasma is determined primarily by the energy of the laser pulses. An increase in the laser power with an increase in the pulse repetition rate does not lead to greater heating of the gas, since the heat release in each individual pulse decreases, and the relaxation processes of heat removal from the dense plasma zone occur over times shorter than a period of the laser pulse repetition (16.6 μs - 0.33 ms). Indeed, at electron temperatures ≥1 eV, the electron thermal conductivity of the plasma is significantly higher than the radiative thermal conductivity, and the thermal wave propagation velocity reaches $10^5$-$10^6$ m/s. At such velocity of the thermal wave propagation, the removal of thermal energy beyond the mw plasma region of ~20-30 mm in size will occur in times of ~$10^{-7}$-$10^{-8}$ s.

In addition, the vibrational temperature of the $C_2$ molecules in the hybrid plasma was measured. To measure the vibrational temperature of the $C_2$ molecules, a sequence of vibronic bands $\Delta v=-1$ of the Swan system ($d^3\Pi_g \rightarrow a^3\Pi_u$ - transition) was selected. The appearance of the vibronic bands and the Boltzmann plot (the logarithm of the vibration level population as a function of the level energy) are shown in figure 6. The spectrum was recorded using the Avantes AvaSpec spectrometer with a spectral resolution of ~1.8 Å.

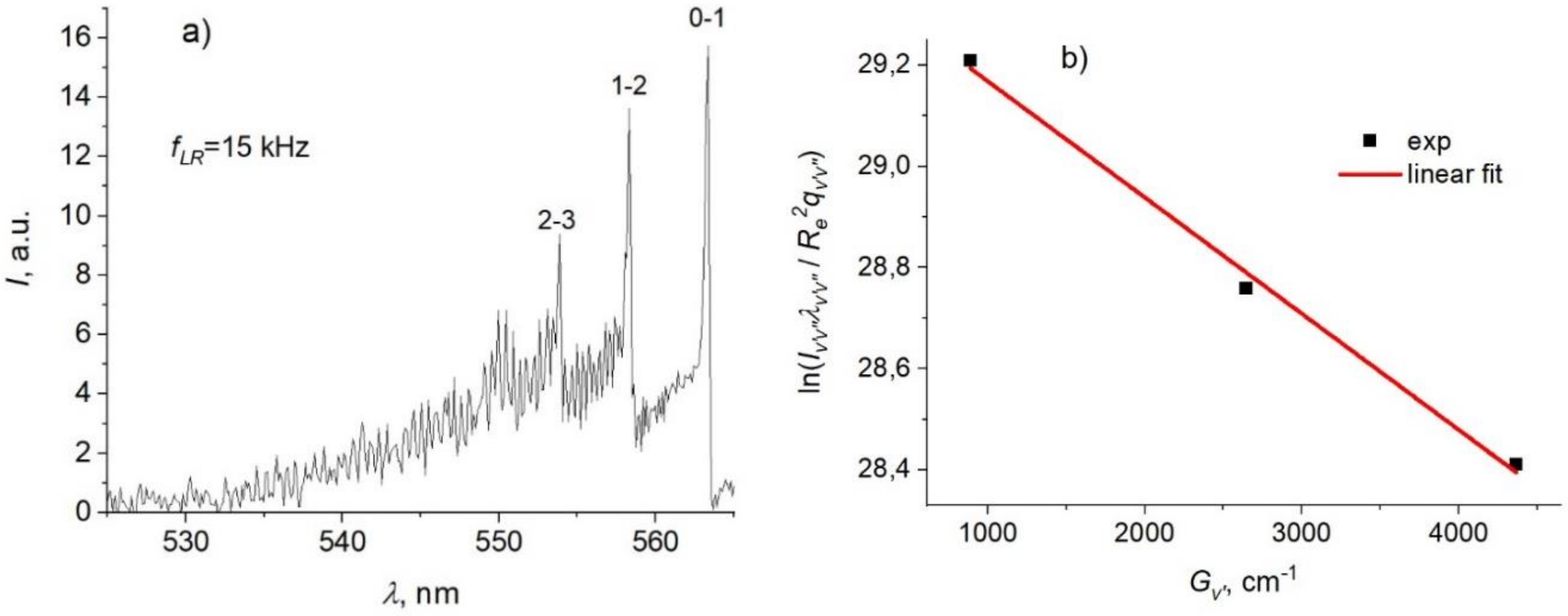

**Figure 6.** a) Typical appearance of vibronic bands of the Swan system (sequence $\Delta v=-1$) in the emission spectrum of the hybrid plasma in a mixture of $89Ar:10H_2:1CH_4$ at a laser pulse repetition rate of 60 kHz; b) The Boltzmann plot and its linear fit.

With an equilibrium distribution of the $C_2$ molecules over vibrational levels, which, as can be seen from Figure 6b, is realized in the hybrid plasma, the vibrational temperature of the $C_2$ molecules can be determined from a slope of the linear dependence of $\ln\left(\frac{I_{v'v''}\lambda_{v'v''}}{R_e^2 q_{v'v''}}\right)$ on the energy of the vibrational levels $\sim G(v')$ using the formula

$$T_v = -\frac{hc}{k}\frac{\Delta G(v')}{\Delta \ln\left(\frac{I_{v'v''}}{R_e^2 q_{v'v''}}\right)}. \tag{3}$$

Here $I_{v'v''}$ is the intensity of the vibrational band, $G(v')$ is the value of the $C_2(d^3\Pi_g)$ vibrational term, $R_e^2$ is the strength of the electronic transition, $q_{v'v''}$ is the Franck-Condon factor. The values of the constants $R_e^2$ and $q_{v'v''}$ for vibronic bands of the $C_2$ Swan system were taken from [34].

The dependences of the vibrational temperature of the $C_2$ molecules in the hybrid plasma on the laser power and pulse energy, compared with the same dependences for the $C_2$ rotational temperature, are shown in figure 7.

The vibrational temperature of the $C_2(d^3\Pi_g)$ molecules exceeds the rotational temperature of these molecules, which is typical for nonequilibrium discharges [35]. The difference between the vibrational temperature and the rotational temperature increases with increasing the energy of laser pulses.

As in the case with similar dependences of the $C_2$ molecule rotational temperature, an increase in the laser power does not lead to an increase in the vibrational temperature of the $C_2$ molecules in the hybrid plasma; on the contrary, the vibrational temperature decreases. At the same time, it is evident from figure 7b that the vibrational temperature of the $C_2$ molecules increases with increasing the laser pulse energy despite a decrease in the pulse repetition rate. A decrease in the vibrational temperature with increasing laser power is associated with a decrease in the energy of laser pulses with an increase in their repetition rate and with fast vibrational-translational (VT) relaxation of the $C_2$ molecules on argon atoms, which occurs over times shorter than the laser pulse repetition period. For example, in the classical $CO_2$-Ar hydrodynamic pair at a pressure of 1 atm and temperatures $T>2000$ K, the VT relaxation time is ~0.1-1 μs [36].

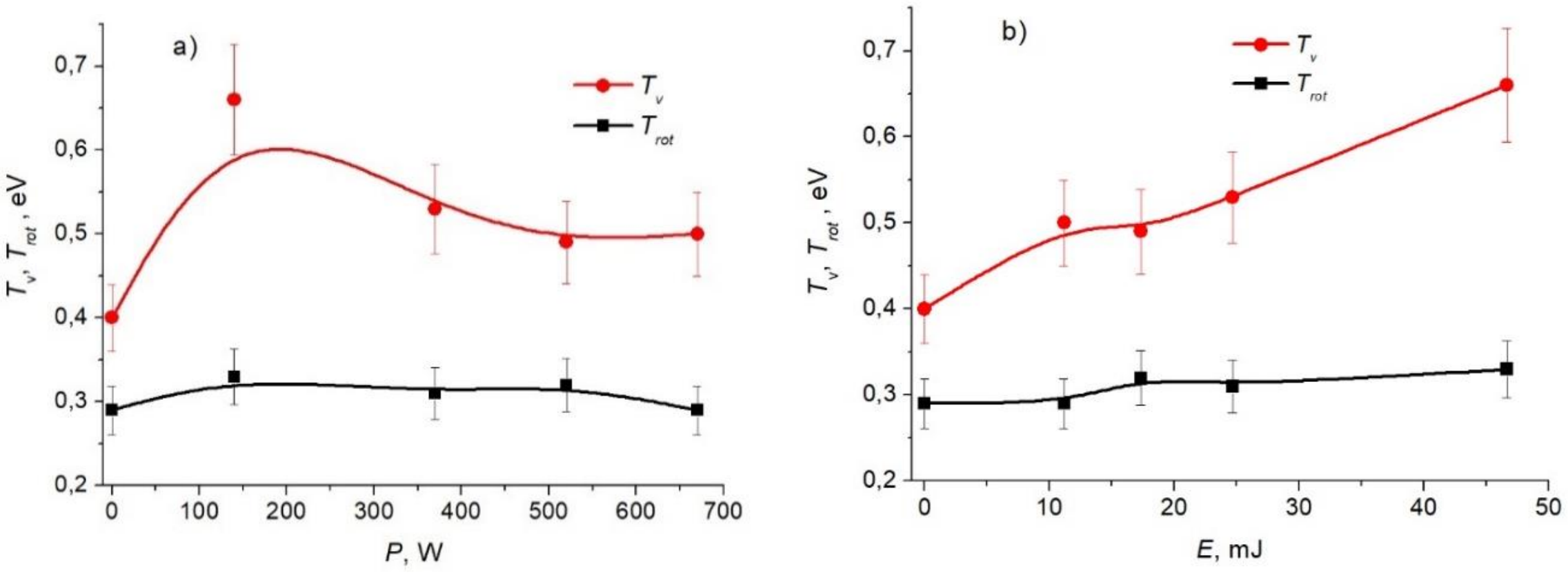

**Figure 7.** Vibrational and rotational temperatures of $C_2(d^3\Pi_g)$ molecules in the hybrid plasma depending on the laser power (a) and the energy of laser pulses (b).

One of the most important plasma characteristics is the density of charged particles (electrons and ions). To determine the electron density, we used the Stark broadening of atomic hydrogen lines, which was noticeable even in the mw plasma. When laser radiation was introduced into the mw plasma, the width of hydrogen lines increased significantly. To measure the Stark broadening, we used the $H_\alpha$ line, which did not overlap with the argon lines and had a high enough intensity to accurately measure the line shape.

Preliminarily, the instrumental function of the recording spectral system was measured using a helium-neon laser. It had the Gaussian shape with a half-width of $\Delta\lambda_I$ = 0.02 nm. Also, based on measurements of the rotational temperature of the $C_2$ molecules, which under the conditions considered is close to the gas temperature [30], the contribution of the Doppler broadening to the $H_\alpha$ line shape was estimated. According to the estimates, the total Gaussian broadening (instrumental and Doppler) of the $H_\alpha$ line shape in the hybrid plasma $\Delta\lambda_G$ does not exceed 0.035 nm.

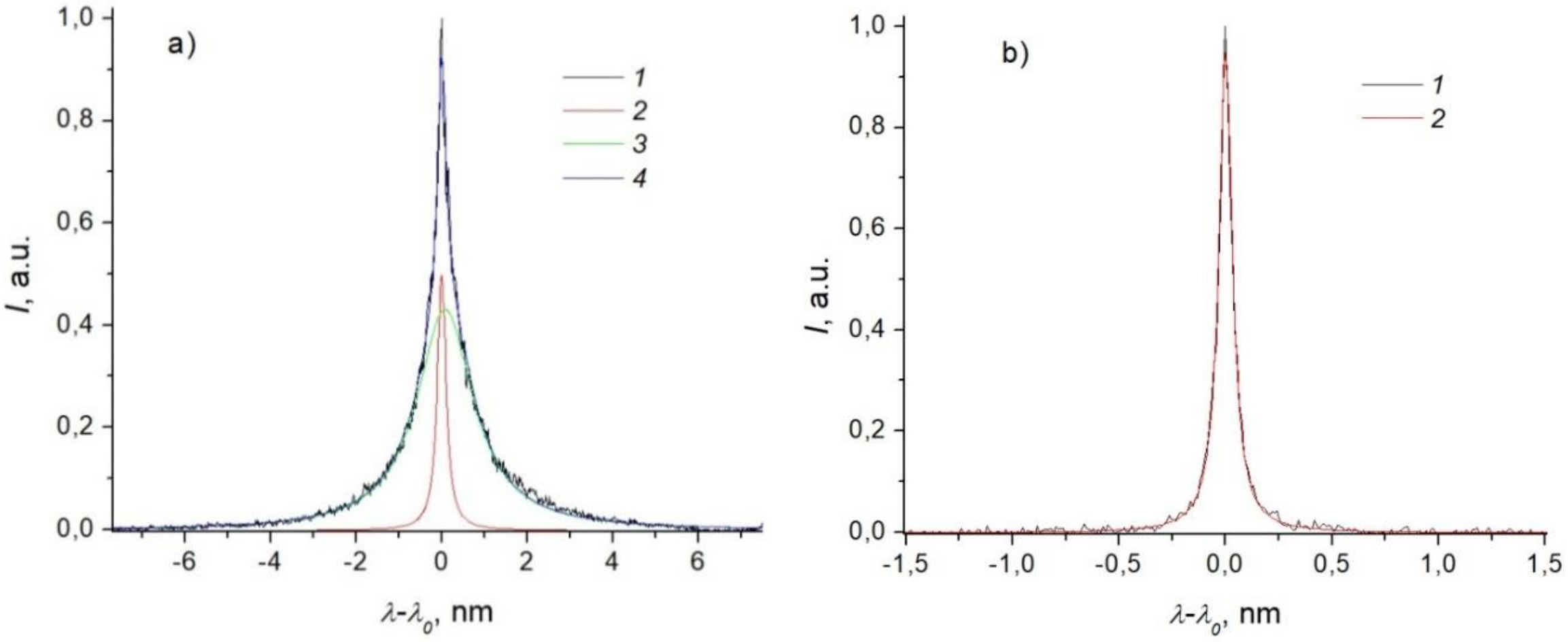

**Figure 8.** Shape of the $H_\alpha$ line observed in the radiation of the hybrid and mw discharges: a) the hybrid plasma at the $CO_2$ laser pulse repetition rate of 15 kHz, 1 – measured $H_a$ shape, 2, 3 – narrow and wide contours of the approximation, 4 – two-contour approximation; b) the mw plasma, 1 – measured $H_a$ shape, 2 – approximation by the Voigt function.

Figure 8 shows the shape of the $H_\alpha$ line observed in radiation of the mw and hybrid plasma. The experimentally observed $H_\alpha$ line shape reflect the integral characteristics of the plasma radiation, since the recording time of the spectra (~several seconds) greatly exceeds the characteristic times of the processes occurring in the plasma.

The analysis of the $H_\alpha$ line shape emitted by the hybrid plasma showed that their width depends on the power /pulse energy of the $CO_2$ laser radiation. The $H_\alpha$ line shape emitted by the mw plasma (figure 8b) is well approximated by a Voigt function. At the same time, the $H_\alpha$ line shape emitted by the hybrid plasma (figure 8a) is approximated by two Lorentz functions (a two-contour approximation). The half-width of the wide contour of the two-contour approximation of the $H_\alpha$ line shape is much greater than the estimated Gaussian broadening (the combined Doppler and instrumental broadening), so in this case, we neglected the instrumental and Doppler broadening.

In cases where the half-width of the contour was comparable to the Gaussian broadening ($H_\alpha$ lines emitted by the mw plasma and the narrow contour of the two-contour approximation of the $H_\alpha$ line), the Stark broadening was extracted using the formula [37]:

$$w_V = \frac{w_L}{2} + \left(\left(\frac{w_L}{2}\right)^2 + w_G^2\right)^{1/2}, \tag{4}$$

where $w_V$ is the observed half-width of the experimental line shape, $w_L$ is the Lorentzian half-width due to the Stark effect, and $w_G$ is the Gaussian half-width due to instrumental and Doppler broadening.

The values of Stark broadening for the narrow and wide profiles of the $H_\alpha$ line in the hybrid plasma spectra, as well as the $H_\alpha$ line in the mw plasma spectra, as functions of the $CO_2$ laser pulse energy are shown in figure 9.

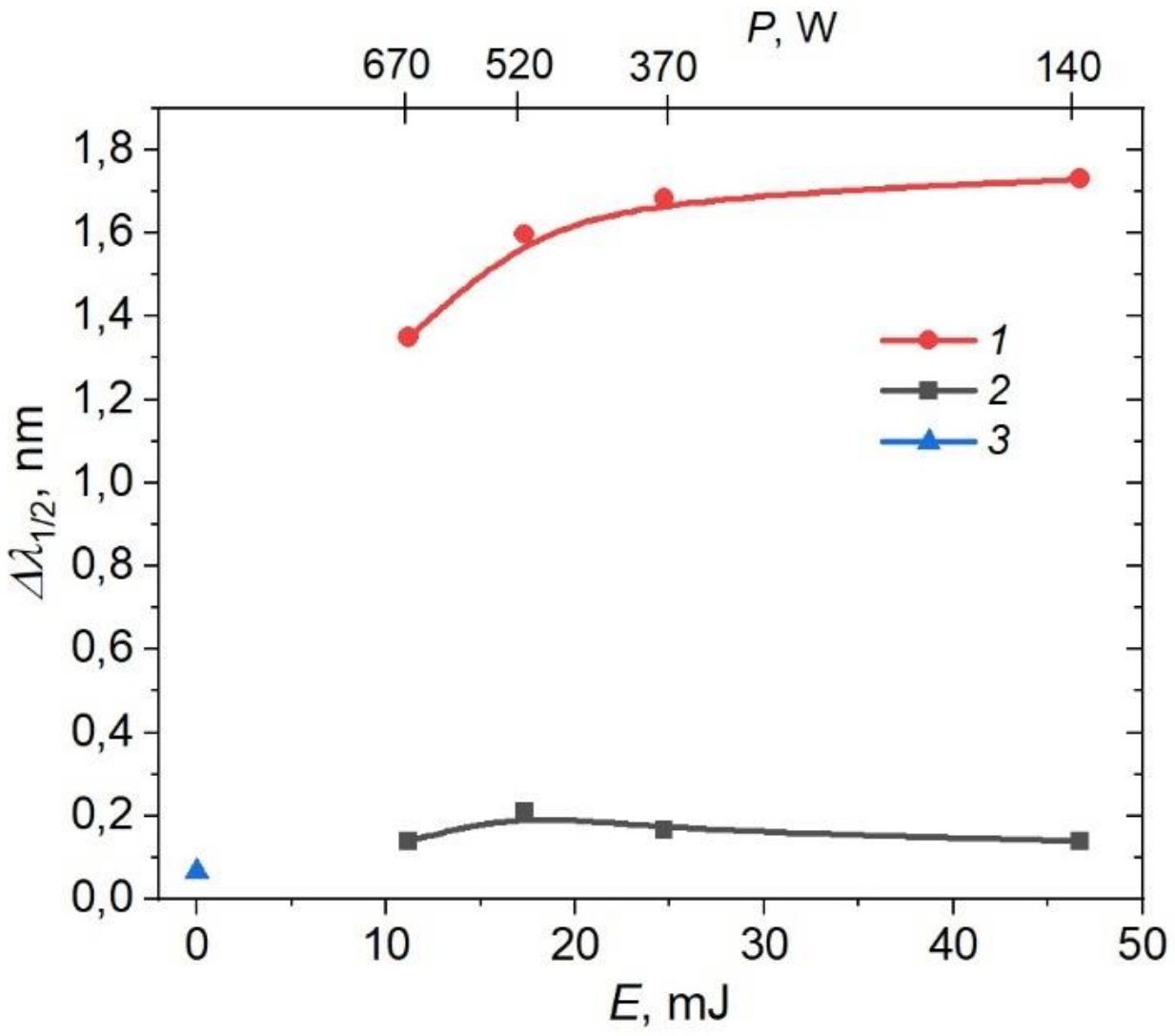

**Figure 9.** Stark contribution to the half-width of the wide (1) and narrow (2) contours of the two-contour approximation of the $H_\alpha$ shape in the hybrid plasma spectra and the $H_\alpha$ Voigt shape in the mw plasma spectra (3) depending on the energy of $CO_2$ laser pulses.

Simplistically assuming that the contours of the two-contour approximation describe the Stark broadening of the $H_\alpha$ line under the influence of micro-fields of two different plasma states with different densities of charged particles, the electron densities $n_e$ corresponding to these plasma states were estimated using the formula [38]:

$$n_e[\text{cm}^{-3}] = (w_S[\text{nm}]/1.31)^{1.56} \times 10^{17}. \tag{5}$$

Figure 10 shows the electron densities of these two hypothetic states of the hybrid plasma as functions of the $CO_2$ laser pulse energy, as well as the electron density in the mw plasma. High electron densities of ~ $(1\text{-}2)\cdot 10^{17}$ $\text{cm}^{-3}$, obtained from the wider contour of the two-contour approximation, apparently match with the electron densities originated upon absorption of laser radiation during the laser pulse exposure (<0.5 μs) and immediately after them (state *1* - dense plasma). The electron density obtained from the narrower contour lies in the range of $(3\text{-}7)\cdot 10^{15}$ $cm^{-3}$ and, apparently, corresponds to electron densities in the time intervals between laser pulses (state *2* - moderate-density plasma), when the electron density in the hybrid plasma tends to their density in the unperturbed mw plasma ($\sim 10^{15}$ $cm^{-3}$).

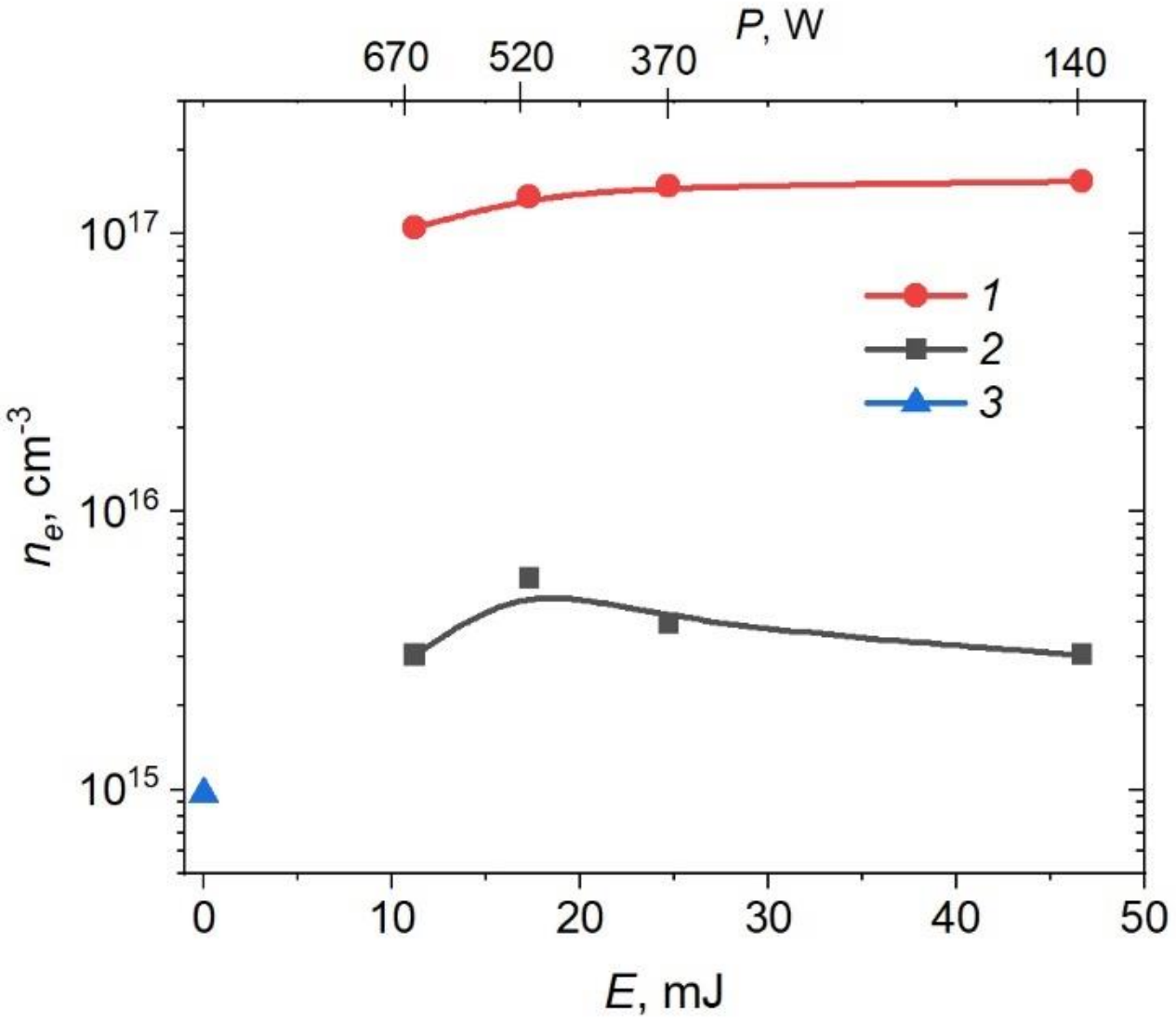

**Figure 10.** Electron density in states *1* and *2* of the hybrid plasma, as well as in the mw plasma, depending on the energy of $CO_2$ laser pulses; *1* – the state *1* of the hybrid plasma, *2* – the state *2* of the hybrid plasma, 3 – the mw plasma.

As figure 10 shows, the electron density in the state *1* of the hybrid plasma increases with increasing laser pulse energy, despite a decrease in the pulse repetition rate. However, increasing the laser power does not increase the electron density in this state; instead, it decreases. The electron density in the state *2* of the hybrid plasma initially increases with increasing an energy of laser pulses, reaches a maximum at the laser pulse energy of ~ 17 mJ, and then decreases.

The increase in the electron density in the state *1* with increasing laser pulse energy confirms the assumption that this density characterizes the plasma state during and immediately after the laser pulse. Considering that at the gas temperature of ~3500K and atmospheric pressure, the density of gas particles (atoms and molecules) is $\sim 2\cdot 10^{18}$ $cm^{-3}$, the ionization degree of gas at this time is $\sim 10^{-1}$ (10%). The electron density in the state *2*, which characterizes the hybrid plasma in the time intervals between laser pulses, initially increases with increasing laser power, but begins to decrease when the laser pulse energy drops to ~17 mJ. In the time intervals between laser pulses, as a result of relaxation processes, the ionization degree decreases by almost 2 orders of magnitude to $(1.5\text{-}3.5)\cdot 10^{-3}$, but it remains higher than the ionization degree in the mw plasma.

Figure 11(a) shows the ratio of the areas of the wide ($S_w$) and narrow ($S_n$) contours of the two-contour approximation of the $H_\alpha$ line as a function of the laser pulse energy. As can be seen, the ratio $S_w/S_n$ increases with increasing the laser pulse energy. This correlation clearly indicates that the state *1* of the hybrid plasma exists during the exposure of laser pulses.

Knowing the ratio of the areas of the wide and narrow contours $S_w/S_n$, as well as the electron densities in states 1 and 2 of the hybrid plasma, we can estimate the $V_1/V_2$ volume ratio of the plasma regions corresponding to each of these states. The intensity of the $H_\alpha$ line corresponding to each of the plasma states is $I_{ki}^{w,n} = s(\lambda_{ki})\frac{hc}{\lambda_{ki}}A_{ki}N_{1,2}V_{1,2}\tau_P\nu_P$, where $s(\lambda_{ki})$ is the sensitivity of the spectral system, depending on the wavelength, $\lambda_{ki}$ is the wavelength of the $H_\alpha$ line, $A_{ki}$ is the transition probability, $N_{1,2}$ is the population of the H(n=3) excited level, associated with hybrid plasma states *1* or *2*, $V_{1,2}$ is a volume of the plasma state *1* or *2*, $\tau_P$ is the pulse duration, $\nu_P$ is the pulse repetition rate, $h$ and $c$ are known constants. Assuming that in each of the two plasma states the density of excited hydrogen atoms $H_{n=3}^{1,2}$ is proportional to the square of the electron density $n_{1,2}$, and taking into account that the emission intensity of the line in each of the plasma states is proportional to the area of the corresponding contour $I_{ki}^{1,2} \sim S_{H\alpha}^{w,n}$, for the $V_1/V_2$ volume ratio we obtain the relation

$$\frac{V_1}{V_2} = \frac{S_{H\alpha}^{w}/(n_1^2 \cdot \tau_{LP} \cdot \nu_{LP})}{S_{H\alpha}^{n}/(n_2^2 \cdot \tau_{mw} \cdot \nu_{mw})}. \tag{6}$$

Here it is assumed that the duration of the state *1* is approximately equal to the duration of the $CO_2$ laser pulses $\tau_{LP}$, and the duration of the state *2* is equal to the mw radiation period minus the laser pulse duration $\tau_{mw} - \tau_{LP}$. The density of excited hydrogen atoms $N_{1,2}$ is $\sim n_{1,2}^2$ in the case when the excited state is populated stepwise: in the first step, dissociation of hydrogen molecules ($e + H_2 \text{->} e + 2H$) or methane molecules ($e + CH_4 \text{ -> } e + CH_3 + H$) occurs, and in the second step, the excited level is populated ($e + H \text{ -> } e + H^*$).

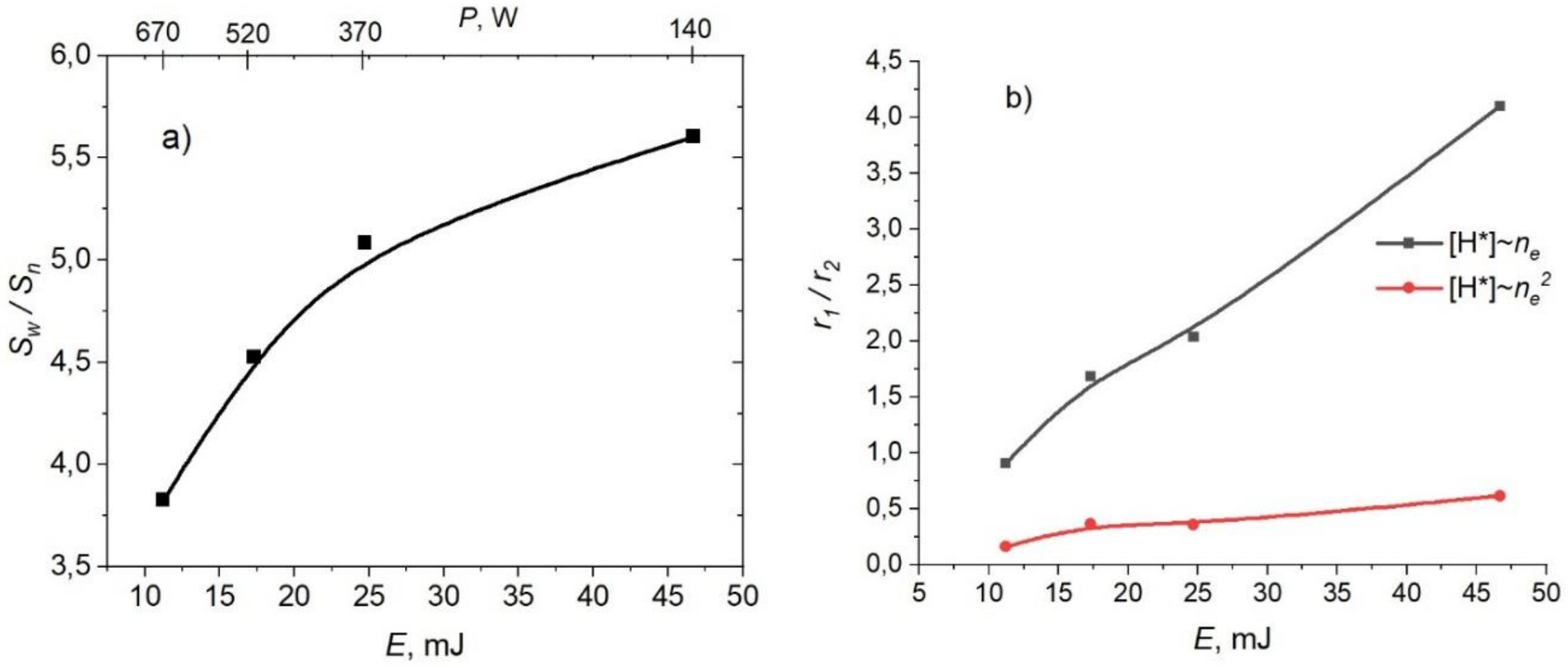

**Figure 11.** Ratio of a) areas of the wide and narrow contours of the two-contour approximation of the $H_\alpha$ line and b) radii of the plasma zones of high $r_1$ and moderate $r_2$ density depending on the energy of the $CO_2$ laser pulses.

By modeling the radiation region as a cylinder of radius $r_{1,2}$ and height $h$, we obtain the relationship between the ratio of the radii and volumes of plasma states 1 and 2 in the form $r_1/r_2=(V_1/V_2)^{1/2}$. The calculated $r_1/r_2$ radius ratio of the plasma regions with high and moderate density as a function of the $CO_2$ laser pulse energy is shown in figure 11(b). The $r_1/r_2$ ratio calculated for the case of direct population of H* atoms ($e + H_2 \text{ ->} e + H + H^*$ or $e + CH_4 \text{ -> } e + CH_3 + H^*$), when $N_{1,2}$ is $\sim n_{1,2}$ is also shown in figure 11(b).

For the experimental values of $S_w/S_n$ (figure 11a) in the case of $N_{1,2} \sim n_{1,2}^2$ the value of the $r_1/r_2$ ratio increases from 0.16 to 0.62 with increasing laser pulse energy in the range of 11-47 mJ, while in the case of $N_{1,2} \sim n_{1,2}$ the $r_1/r_2$ ratio changes in the range of 0.9 - 4. As can be seen, under the assumption of $N_{1,2} \sim n_{1,2}$ the radius of the dense plasma is equal to or exceeds the radius of the moderate-density plasma state, which contradicts the physical process of expansion of the dense plasma region. A more realistic assumption is the stepwise population of excited levels of H* atoms. Thus, the volume of the dense highly ionized plasma region increases with increasing laser pulse energy and at a pulse energy of ~47 mJ (pulse repetition rate of 3 kHz) it tends to the volume of the mw plasma region.

## Conclusion

It was shown, that the plasma of the pulsed-periodic mw discharge in the $89Ar:10H_2:1CH_4$ mixture at atmospheric pressure is nonequilibrium. The rotational and vibrational temperatures of the $C_2(d^3\Pi_g)$ molecules are ~0.3 and 0.4 eV, respectively, and the electron density is $\sim 10^{15}$ $cm^{-3}$. Injecting radiation of the pulsed $CO_2$ laser into the mw plasma leads to the formation of the hybrid plasma with higher rotational and vibrational temperatures of the $C_2$ molecules and higher electron density, which increase with increasing the laser pulse energy. The electron density in the hybrid plasma during the $CO_2$ laser pulses reaches $\sim 2 \cdot 10^{17}$ $cm^{-3}$, which is two orders of magnitude higher than the electron density in the mw plasma. Moreover, the electron density in the hybrid plasma during the time intervals between laser pulses is more than an order of magnitude higher than the electron density in the mw plasma.

Increasing the laser pulse energy with decreasing the pulse repetition rate and laser power leads to an increase in the dense plasma density (~1.5-2 times) and a significant, up to fourfold, increase in the dense plasma volume. The latter may be due to both increased absorption of the laser energy by mw discharge electrons in a high-intensity laser field, resulting in increased ionization, and a confinement of detonation wave electrons by the mw field. Furthermore, increasing the laser pulse energy promotes an increase in the gas temperature and an increase in the vibrational energy of the $C_2$ molecules. The latter should be taken into account when analyzing conditions suitable for the synthesis of diamond-like coatings in the hybrid plasma supported by the pulsed-periodic mw radiation and the pulsed $CO_2$ laser radiation.

## Funding

This work was supported by Russian Science Foundation grant No. 25-29-00816.

## Conflict of Interest

The authors declare that they have no conflicts of interest.